# An Integrated Text Mining Framework for Crime Intelligence Extraction from Multi-Source Online News Reports in Nigeria

Kabir Alamu Suleiman[*]

Department of Information Systems, Federal University of Technology, Akure (FUTA), Nigeria

Corresponding Author’s email: [*]suleimanifs172382@futa.edu.ng

## Abstract

*Various types of crimes such as kidnapping, theft, and murder happen in Nigeria with varying rates across states. The knowledge of hotspots of each crime could help visitors and residents to avert risks properly. This intelligence can also assist security agencies in strategising and countering these crimes effectively. Traditional approaches have been mostly reactive, with law enforcement agents responding to crimes after they occur. Research in utilising dynamic data from the web to identify crime hotspots and derive crime intelligence in Nigeria is limited. This study explores the application of text mining techniques on online news reports to identify crime types and detect crime-prone locations in Nigeria. A data collection interface was built with Streamlit to automatically scrape raw crime news data from three major Nigerian news websites: AIT News, Channels Television, and Daily Trust. For this study, news articles published from 2022 to 2026 were extracted. The collected corpus was pre-processed, labelled, and analysed using text-mining techniques, including keyword extraction, frequency analysis, and named entity recognition, to identify crime types and associated geographic locations. The study further introduced inter-source disparity analysis using the coefficient of variation (CV) to evaluate reporting consistency among news platforms. This analysis reveals notable spatial patterns of crime incidents, with Kaduna, Lagos, and Abuja consistently emerging as major hotspots for crimes, while Kaduna and Katsina notably show kidnapping crime report dominance. This approach provides a scalable method for monitoring crime trends and can support security agencies and policymakers in developing proactive crime prevention strategies. This research is geographically limited to Nigeria; however, the framework is replicable for other locations.*

## 1. Introduction

Crime is no doubt one of the most pressing challenges confronting Nigeria as a nation. Incidents of kidnapping, murder, fraud, banditry, and violent attacks are reoccurring event and have continued to affect citizens across various regions of the country. These criminal activities contribute to loss of life, economic instability, population displacement, and declining public trust in security institutions (Ashibi, 2023).

Conventional crime monitoring approaches in Nigeria rely primarily on official law enforcement reports and manual documentation. These approaches are often reactive, delayed, and limited in coverage (Sani et al., 2025). A recurring motivation for existing crime mapping literature confirms the absence of a reliable, real-time, and official crime report repository that is available to the public. However, online news platforms continuously publish large volumes of crime-related news that can provide valuable real-time insights into crime trends and geographical distributions. The rapid growth of digital media has transformed these news platforms into major repositories of crime-related information. Nigerian news websites publish crime news as they happen daily, providing near-real-time information about criminal activity across different regions of the country (Adeyinka et al., 2024). Nevertheless, this information is usually available for extraction in unstructured textual format, making large-scale analysis difficult when using traditional analytical approaches.

Recent advancements in Natural Language Processing (NLP), text mining, and machine learning have enabled automated extraction of meaningful information from unstructured textual data.

These technologies are increasingly applied in areas such as sentiment analysis, misinformation detection, healthcare analytics, and security intelligence. For instance, Nalini et al. (2021) applied sentiment analysis using text mining techniques to extract insights on seafarers' medical documents. Hassani et al. (2020) also highlighted the usefulness of text mining in big data analytics. According to the authors, text mining can help organisations extract meaningful insights from unstructured data sources. The application of text mining techniques can also help in identifying crime trends and patterns in large volumes of data, which can inform decision-making processes. However, research focusing on automated crime hotspot analysis using Nigerian online news data remains limited.

Adesina et al. (2022) presented a paper on Investigating Data Mining Trend in Cybercrime among Youths. The study utilised a descriptive survey design and selected 418 participants through simple random sampling from cybercriminals in police custody in Ibadan, Nigeria. The authors’ main objective was to investigate the emerging trend in cyber dynamics among youths using statistical tools in Ibadan, Nigeria. They found significant positive relationships between social influence and cybercrime prevalence, and economic influence and cybercrime prevalence among youth in Africa. The research work is limited in spatial scope to a single locality, Ibadan; the authors also limited the crime type to cybercrime.

Notable among the literature that attempts to properly map crime hotspots in Nigeria are the work of Oyinloye et al. (2023) and Mairiga et al. (2023). Oyinloye et al. (2023) presented the Detection and Mapping of Violent Crime Hotspots in Southwestern Nigeria. Southwestern Nigeria is one of the six geopolitical zones in Nigeria. It comprises six states, namely Ekiti, Lagos, Ogun, Ondo, Osun and Oyo. The research was aimed at detecting, mapping, and analysing violent crime hotspots using Geographic Information Systems tools. It was also designed to investigate the causes and consequences of violent crimes in specific locations. The study utilised historical crime data sourced from an open-source global mapping platform, the Nigeria Police, Customs and Civil Defence Corps. Crime data were also obtained from National dailies and social media. The authors further sourced crime data from the field study by administering questionnaires in some selected communities in the six states of the region. In the design of the questionnaire, the study adopted mixed techniques -qualitative and quantitative methods. The use of multiple techniques in the research design allowed the investigator to take advantage of both numeric and non-numeric data, which enhances a more inclusive analysis and hence improves the data results. As for Mairiga et al. (2023), crime mapping and hotspot analysis within Jalingo, Nigeria was examined by leveraging geospatial data and Geographic Information Systems (GIS). The researchers utilised Kernel Density Estimation to transform historical police records into visual maps that identify specific high-risk zones, with the study highlighting drug abuse and theft as the most reported offences. Both Mairiga et al. (2023) and Oyinloye et al. (2023) are limited in spatial scope, as are Adesina et al. (2022), due to their focus on a specific region of the country.

Carvalho & Costa (2023), in their quest to identify text mining applications in public security, explored “Text Mining and Analytics for Applications in Public Security: an in-depth dive into a systematic literature review”. The authors reviewed 194 published studies between 2014 and the first half of 2021. They analysed technological tools and future research directions in public security. The systematic review has broad coverage across categories of crime and was not specific to any particular country.

This current study addresses the gaps in existing literature by proposing a text mining framework for extracting crime intelligence in Nigeria using online news reports collected from three reputable news websites. Unlike previous studies that rely on single-source news records, this work incorporates multi-source harmonisation and inter-source consistency analysis to ascertain the reliability of detected crime hotspots.

The rest of this paper is organised as follows: the next section covers the materials and methods utilised, while the results and discussion will be presented in section 3. The conclusion of the study will be obtainable in the last section.

## 2. Materials and Method

This study employed a retrospective exploratory research design using text mining and NLP techniques to analyse crime patterns in Nigeria. Since no comprehensive and publicly accessible crime database was found, news media were treated as a proxy data source, and a text-mining pipeline was built to collect crime-related news articles from various national news platforms. The approach involved systematic collection and computational analysis of unstructured textual data from online news reports published between January, 2022 and March, 2026. The methodology combined web scraping, data pre-processing, location extraction from news, machine learning algorithms to identify crime types, and spatial distributions. The architecture is illustrated in Figure 1 below.

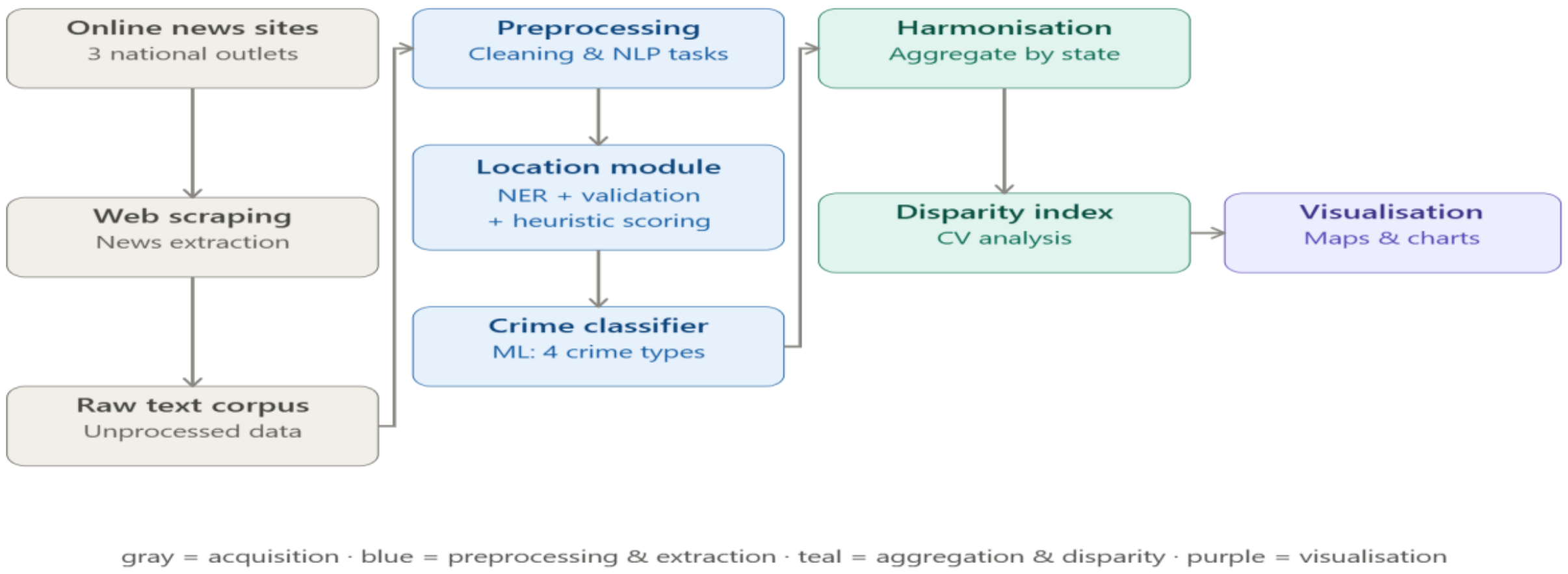

Figure 1: System architecture of the proposed framework.

### 2.1 Data Collection

Articles were extracted from three Nigerian online news platforms: Channels TV, AIT, and Daily Trust. These three sources were selected due to their scrapeable website structure. A few other national news websites were shortlisted in the beginning but were filtered out due to factors like “anti-crawling” policies, too few crime news reports per month, mixed news with no particular tag or archive for crime news, and other website scraping security challenges. For continuous use and ease of data collection, a data collection user interface was designed using *Streamlit*- an open-source framework that allows creating and sharing machine learning projects as interactive data apps.

The user interface was built in such a way that users are allowed to select a data source from any of the three national news websites for scraping, with a slider to set the number of news web pages to scrape from the website and download as a CSV file. Figure 2 captures the design flow of the interface. On the back end of the interface, the Python *BeautifulSoup* library was deployed to parse Hypertext Markup Language (HTML) content. Since each of the news platforms employs a Document Object Model (DOM) structure unique to them, the scraping scripts are specific to each. Platform-specific HTML tags and Cascading Style Sheet (CSS) class attributes were used to match individual news articles while also using the *Regex* function where required. Exception handling techniques were incorporated to prevent crawler termination; a two-second delay was also introduced between successive requests to minimise server load.

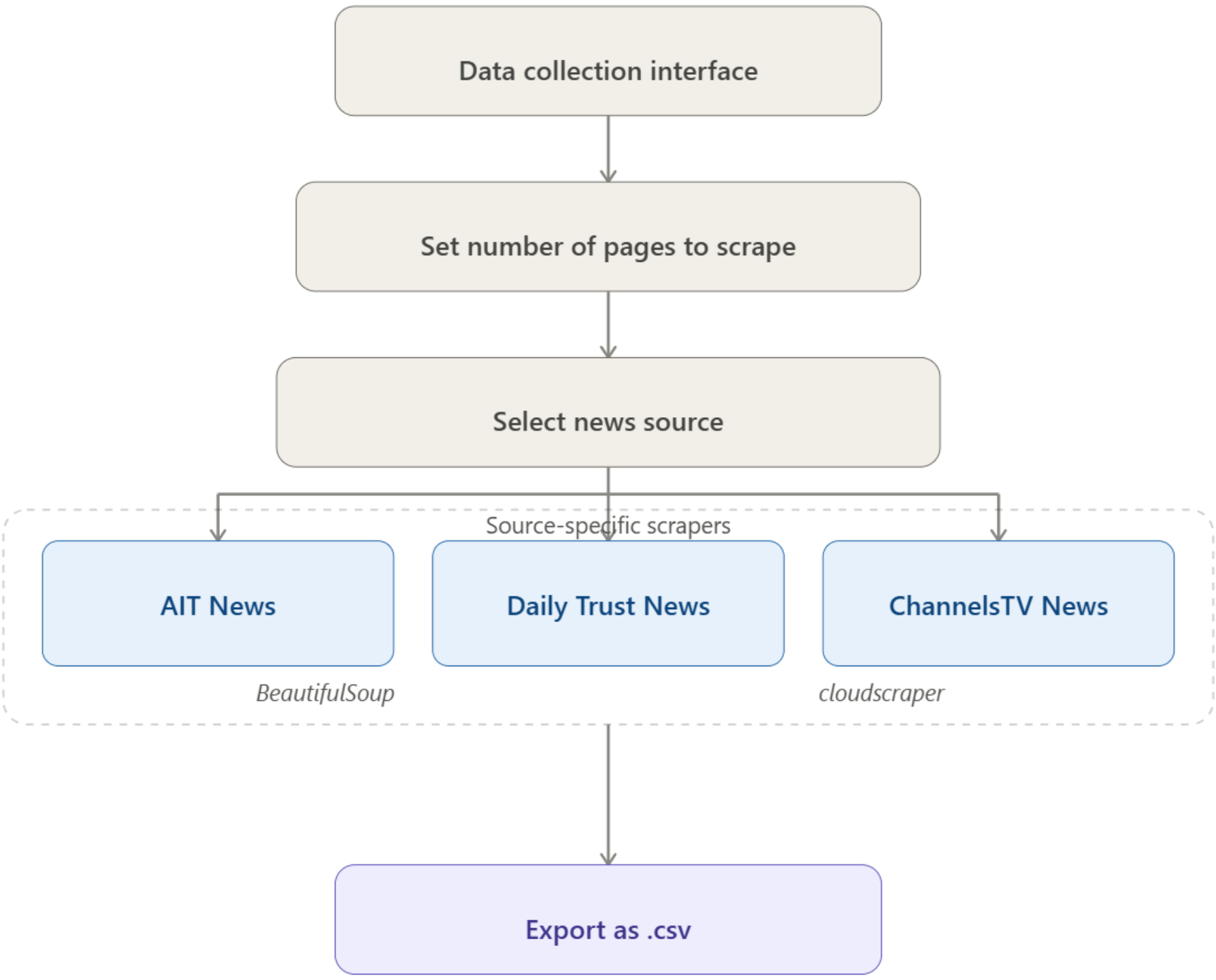

Figure 2: Flowchart for the proposed news scraping interface

The process has a double-scraping stage; the initial scraping stage is done with the designed interface and focused on collecting articles’ metadata rather than the full article texts. The extracted URLs are then automatically revisited to extract the complete textual contents as well as other data that would be helpful for crime categorisation and location extraction.

## 2.2 Text Pre-processing

Due to the uniqueness of each platform’s DOM structure, the pre-processing was also done separately. However, the general template is: stripping of HTML tags, lowering cases, removing URLs and alphanumeric characters, collapsing whitespaces, removal of “related news” blocks, and applying segmentation and tokenisation. This process required manual inspection of the pages and identifying the patterns of unwanted text. For instance, some news platforms insert ads after the first paragraph, while some add a “you may also like” block for related stories in between articles.

## 2.3 Crime Location Extraction

One of the challenges encountered in the use of news reports for crime mapping is that these news platforms do not explicitly group crime news by the Nigerian states where they happened. Even though human readers can easily deduce the states, the proposed system requires extra configuration to pick out the crime location from each news report. News articles often reference multiple geographical locations, like the location of previous occurrences, administrative jurisdiction, contextual background and the main location of the incident. Therefore, relying on Named Entity Recognition (NER) would result in extracting multiple locations, as generic NER produces local government areas, street names, and non-Nigerian locations mentioned in the article.

To solve this, this study uses a heuristic that assigns some weight to location entities that co-occur in the same sentence with declared crime keywords, and assigns a higher weight to Nigerian state names that appear within the opening sentence of each article. This heuristic is motivated by the inverted pyramid model of reporting, whereby news reporters present the most newsworthy information in the leading paragraph before providing supporting details (Telg & Lundy, 2024). This heuristic was also validated by manual inspection of 100 randomly selected news extracts showing the state of occurrence in the first paragraph of the article. A rule-based data canonicalisation was done to standardise the spelling and format of some states. For instance, “FCT”, “Abuja”, and “Federal Capital Territory”; “Cross-river” and “Cross River”. The complete algorithm is expressed in pseudocode as displayed in Algorithm 1 below.

Algorithm 1: Hybrid Location Extraction for Crime News Contents

```
Input:
        T:          pre-processed article text
        S:          reference set of 37 Nigerian locations (36 states + FCT)
        K:          set of crime-indicative keywords
        w1, w2:     position and proximity weights

Output:
        R:          extracted crime-location state for article T (or NULL if none found)

procedure EXTRACTLOCATION(T, S, K)
sentences ← SENTENCESEGMENT(T)
candidates ← ∅

    // Step 1: Named Entity Recognition
entities ← NER(T)
for each entity e in entities do
   if e ∈ S then     // rule-based validation against state list
      candidates ← candidates ∪ {e}
   end if
end for

   if candidates = ∅ then
```

```
          return NULL      // no valid Nigerian state found
      end if

      // Step 2: Heuristic scoring of candidate states
   for each state s in candidates do
        // weight +5 if s appears in headline / first 2 sentences
      score_position(s)   ← POSITIONSCORE(s, sentences)
        // weight +3 if s co-occurs with a crime keyword in the same sentence
          score_prox(s)  ← PROXIMITYSCORE(s, K, sentences)
          score_total(s) ← w1·score_position(s) + w2·score_prox(s)
      end for

      // Step 3: Select highest-scoring state
      R ← max_{s ∈ candidates} score_total(s)
      return R
  end procedure
```

## 2.4 Crime Classification

Like the location challenge, the news platforms do not usually classify the crime news on any criteria. However, identifying the crime type is central to this study, as it also aim to analyse predominant crimes. The crime news articles were classified into four categories: Kidnapping, Murder, Fraud and Violence using a supervised classification model originally developed in 2025 and trained on 1,138 well-labelled reports scraped from *nigeriacrime.com* (Suleiman & Odugbenro, 2026). Nigeriacrime.com is an independent website that reports crimes in Nigeria in a categorised form (a screenshot of the homepage is shown in Figure 4). From the available crime categories on the website, news reports on kidnapping, murder, fraud, abuse, and domestic violence were scraped. Abuse and domestic violence categories were later merged during data preparation due to their similarity in contextual meaning. The corpus extracted from this website has a reasonably balanced distribution across categories, as presented in Table 1.

Table 1: Crime Classification Class Distribution

| Category | Count |
| --- | --- |
| Violence | 386 |
| Kidnapping | 261 |
| Murder | 249 |
| Fraud | 242 |

TD-IDF feature extraction was performed on the dataset before being used to train four different machine learning models: Multinomial Naïve Bayes, Logistic Regression, Random Forest, and Support Vector Machine, to predict crime categories based on crime content. The models' accuracy scores were compared, and the best model was saved as a pickle file for subsequent prediction.

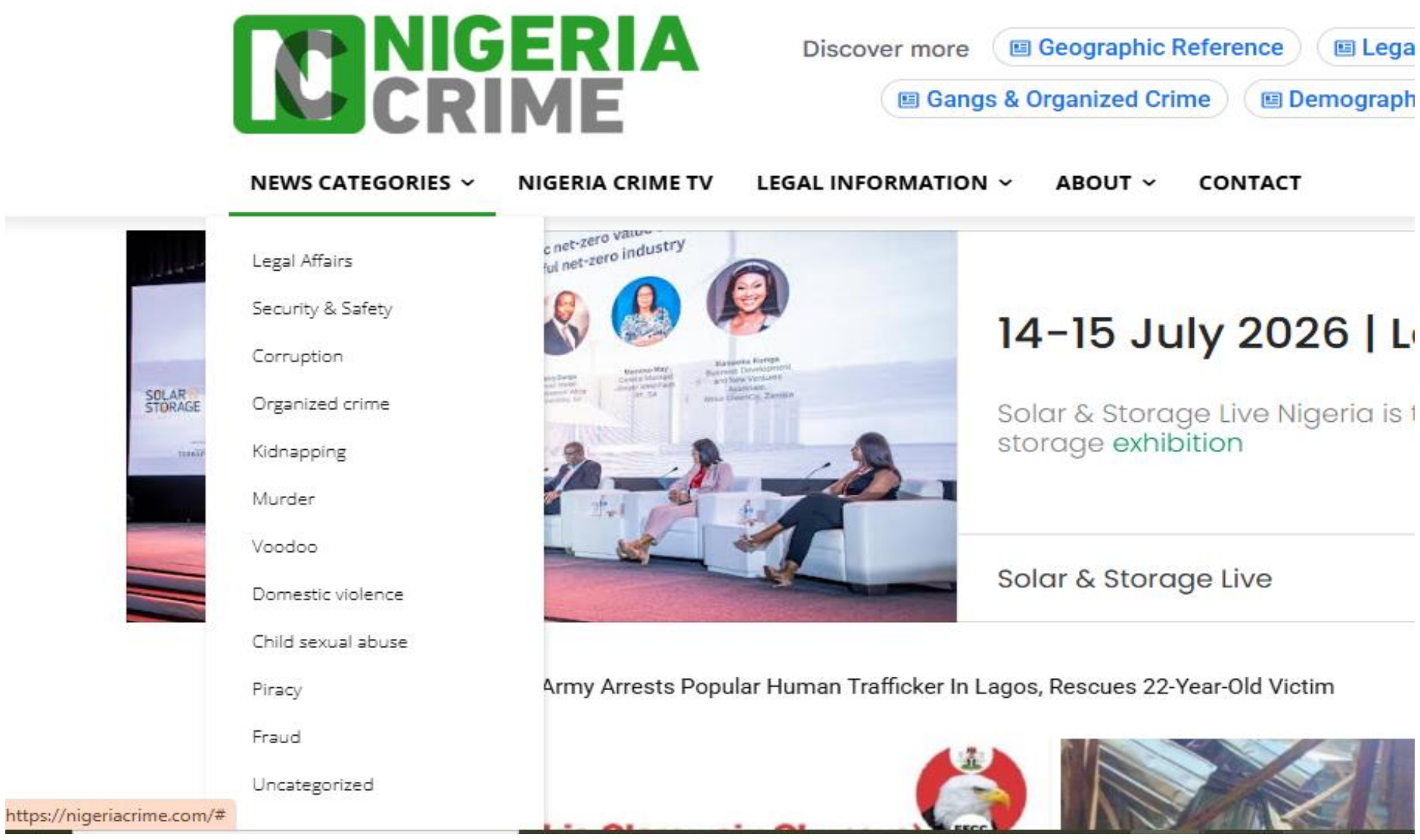

Figure 3: Screenshot of the nigeriacrime website displaying crime categories.

## 2.5 Multi-Source Harmonisation

Since the three news outlets were scraped and processed independently, their resulting state-level tables could not be directly compared without harmonising the data from the sources. Furthermore, due to the difference in the number of reported incidents by each outlet, an incident may be omitted by a source but captured by another; therefore, a multi-source harmonisation was performed.

A harmonised table was derived from the normalised source tables by keying on the “state” column instead of the row position or index columns to avoid possible misalignment errors that could arise from the independently sorted tables. The harmonised table contains the crimes in each crime category summed up across all states for each of the outlets. This table also computes the combined crime count per state and indicates the dominant crime type. This harmonisation does not attempt to identify or de-duplicate a single incident that was reported by multiple sources.

To assess the consistency of how the three news outlets reported the same underlying crime, the coefficient of variation (CV) was computed for each state/crime category combination across the three sources. For a given state and crime category, let $x_1$, $x_2$, $x_3$ represent the number of incidents reported by AIT, Channels TV, and Daily Trust, respectively. The coefficient of variation is defined as:

$$CV = \frac{\sigma}{\mu} \tag{1}$$

Where $\sigma$ is the sample standard deviation, and $\mu$ is the mean of $x_1$, $x_2$, and $x3$. A small constant $\in = 1 \times 10^{-9}$ was added to the denominator to prevent division by zero

# 3. Results and Discussion

## 3.1. Results

This chapter presents the results from the proposed text-mining framework described in the preceding chapter and interprets the findings in relation to the research goals and established body of knowledge on the subject matter.

### 3.1.1. Data Collection Interface

The automated crime news scraping system described in Section 2.1 was designed for reusability with a user-friendly interface that abstracts the text parsing technicalities. The resulting interface is shown in Figures 4 and 5.

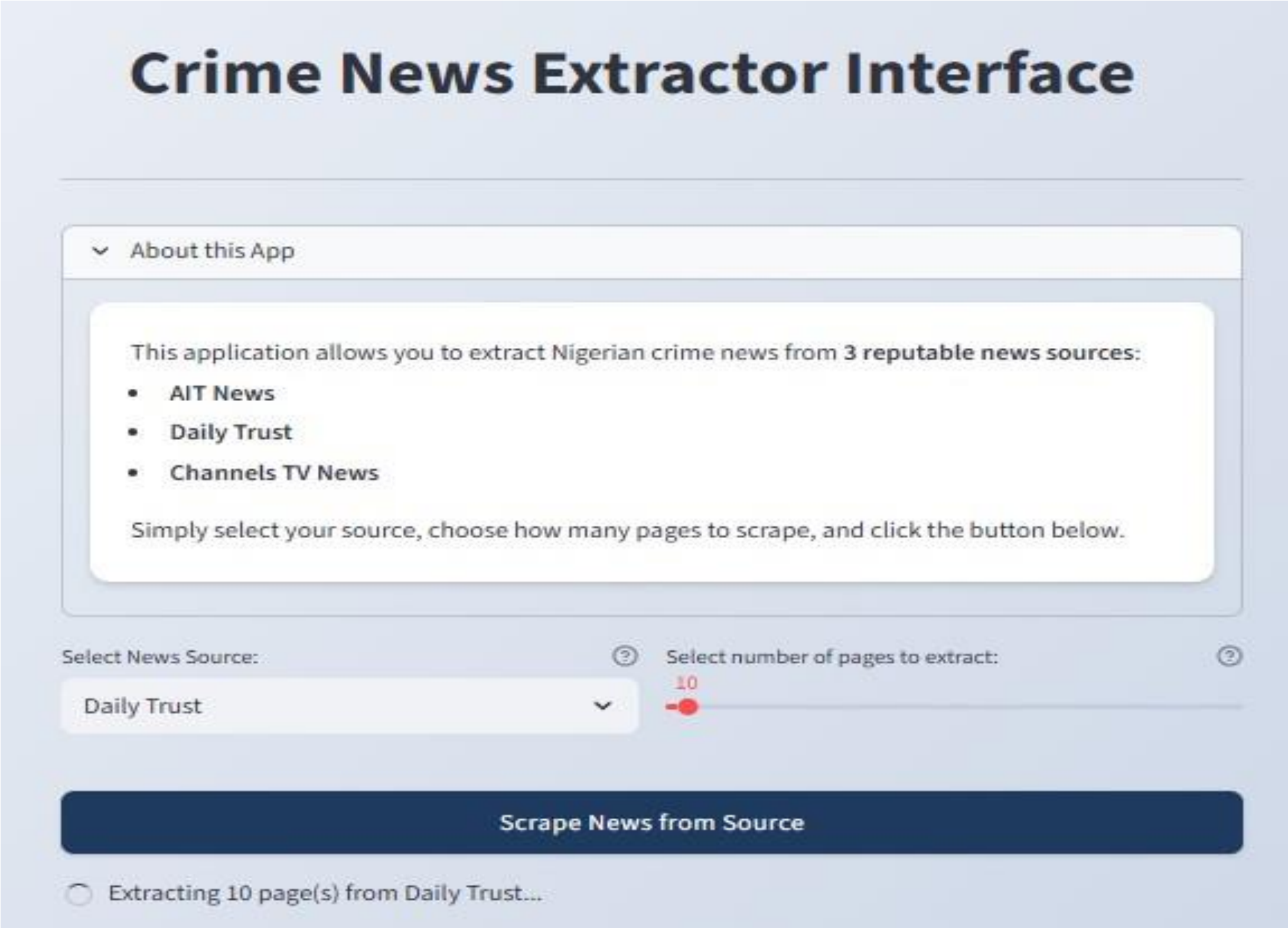

Figure 4: Screenshot showing the data collection interface processing a 10-page request.

After a successful scraping, the extracted data is displayed in a web frame as shown in Figure 5 and can be inspected before being downloaded as a CSV file for further manipulation. The interface allows for one news source at a time. The higher the number of pages to scrape, the longer the time it would take to extract.

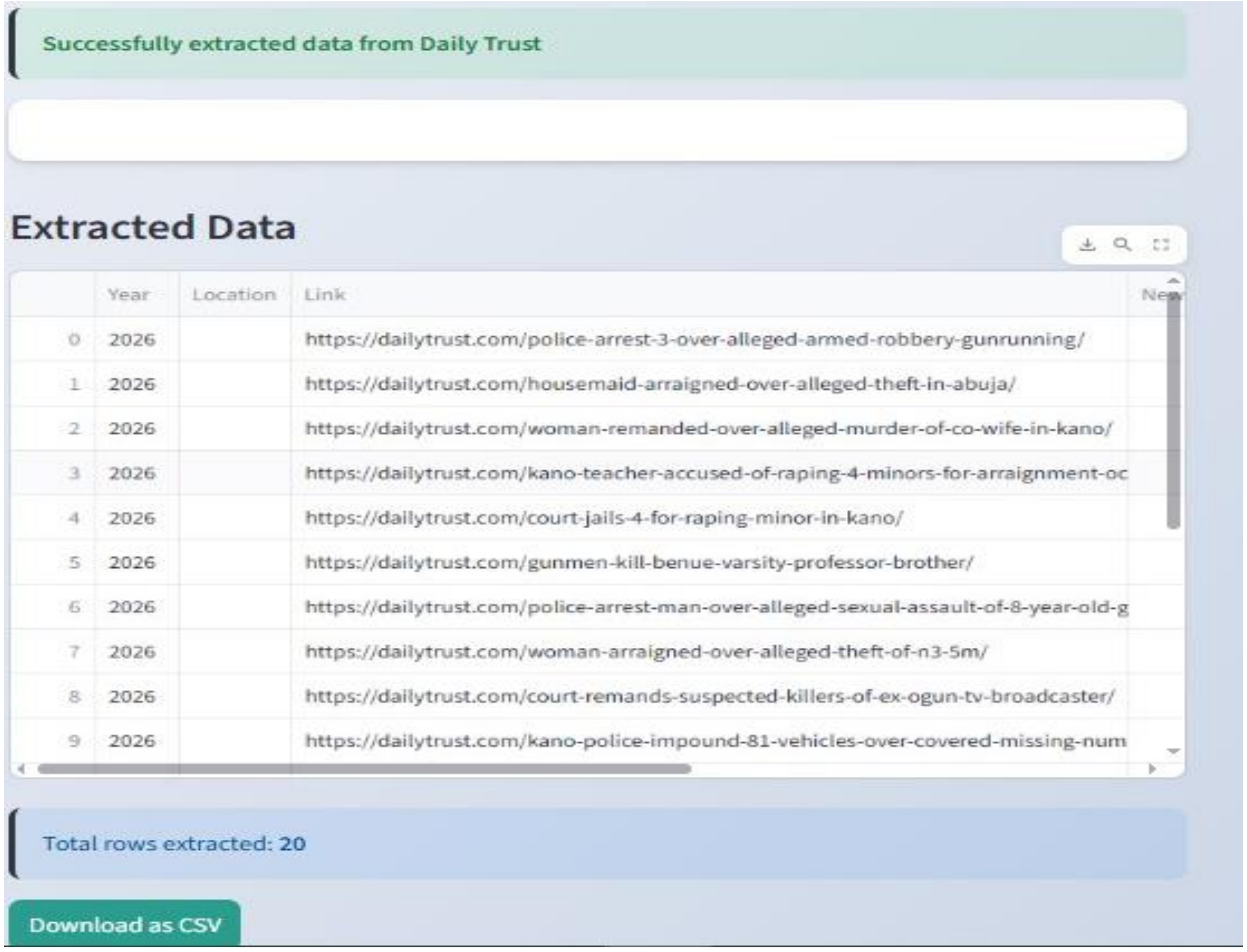

Figure 5: Screenshot of the interface displaying extracted data from previous request.

### 3.1.2. Corpus Composition and Classifier Performance

A total of 3,994 crime news articles published between January, 2022 and March, 2026 were retrieved from the three news sources before data cleaning. After the cleaning, 3,672 articles were left. Table 2 presents the article counts per source.

Table 2: Article counts per source before and after cleaning

| Source | Raw Articles Retrieved | Discarded Articles | Final Article Count |
| --- | --- | --- | --- |
| AIT News | 761 | 37 | 724 |
| Channels Television | 2,040 | 164 | 1,876 |
| Daily Trust News | 1,193 | 121 | 1,072 |
| **Total** | **3,994** | **322** | **3,672** |

Following the procedure described in Section 2.4, a separate set of 1,138 well-labelled Nigerian crime news articles was extracted and cleaned. The articles were split into training and test sets at an 80:20 ratio, using stratified random sampling to preserve each category's proportion in both sets. This produced a training set of 911 articles and a held-out test set of 228 articles. Four candidate models were trained with these sets; their performance comparison is displayed as a bar chart, as shown in Figure 6.

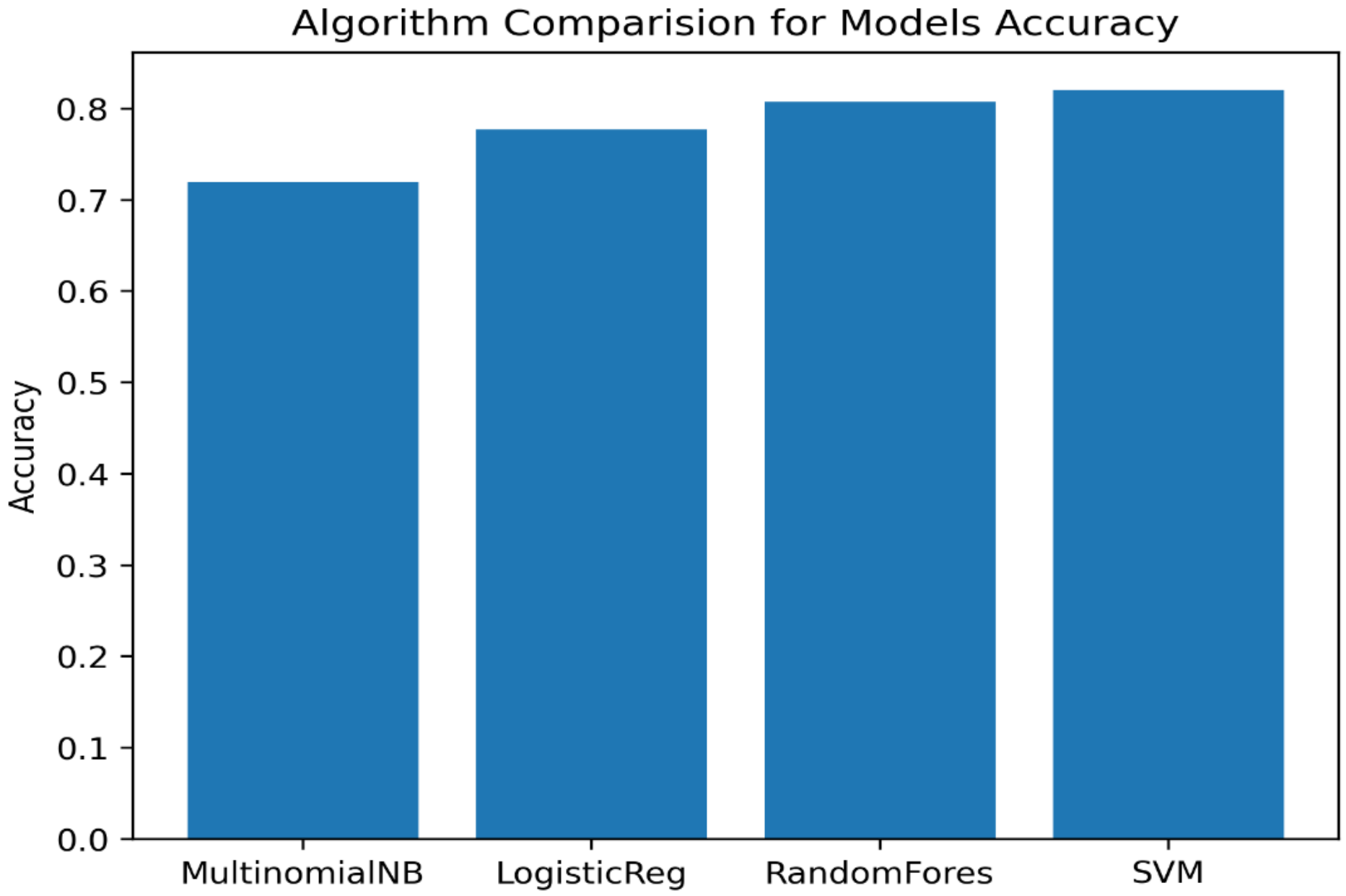

Figure 6: Algorithm comparison for the classifier

Multinomial Naïve Bayes, Logistic Regression, and Random Forest had overall accuracies of 72%, 78% and 81%, respectively, while Support Vector Machine (SVM) algorithm achieved an overall accuracy of 82%. The macro-averaged F1-score was evaluated and also found to be 0.82, indicating stable and balanced performance across all four crime categories. Therefore, SVM was selected as the final classifier and used to label the uncategorised news articles from the other three news outlets. The corresponding confusion matrix shown in Figure 7 depicts that the SVM text classifier performed quite well overall, properly predicting 187 documents out of 228.

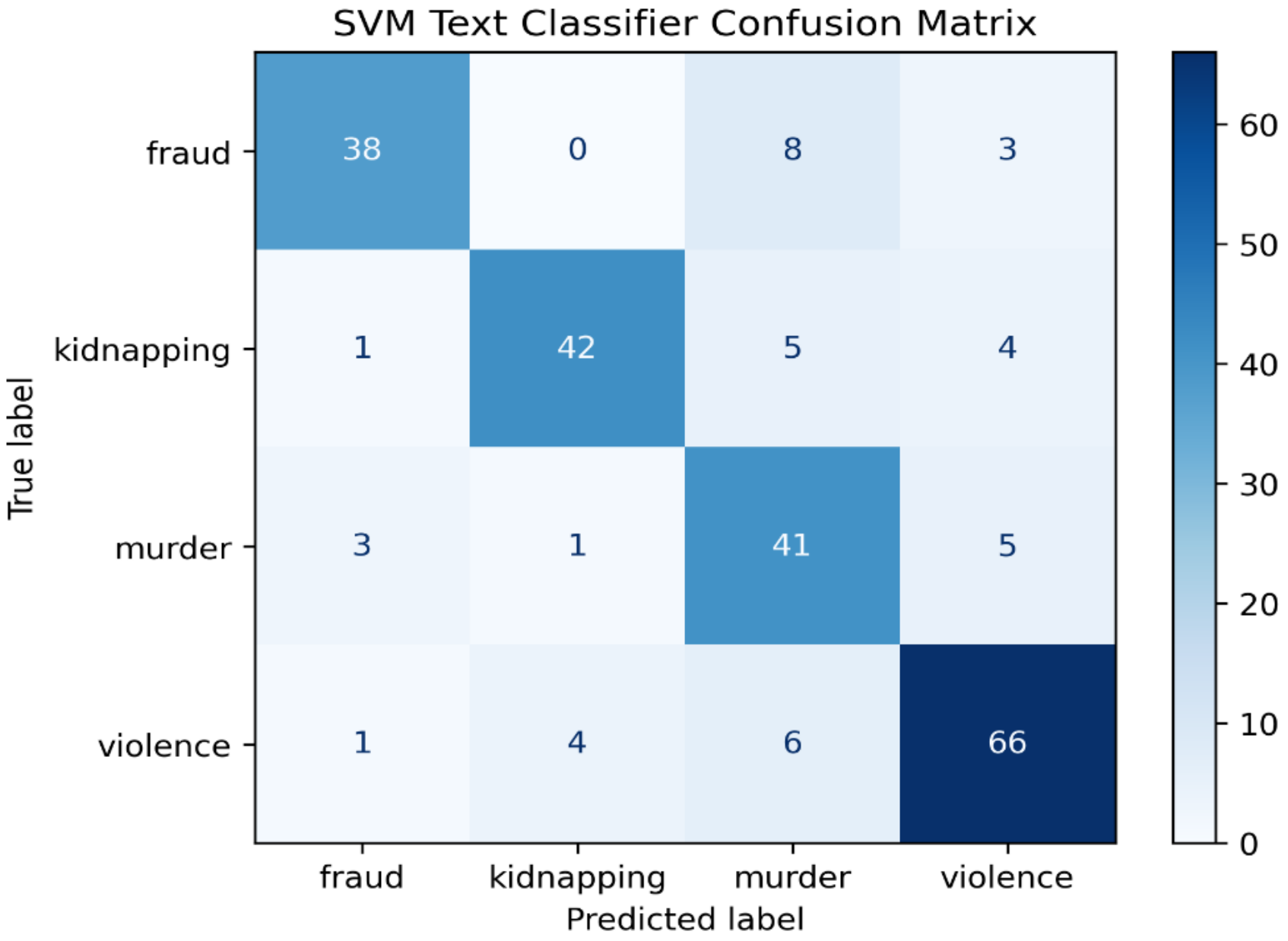

Figure 7: Confusion matrix for the SVM algorithm

### 3.1.3. Location Extraction Validation

To assess the reliability of the hybrid Named Entity Recognition and heuristic-scoring method described in Section 2.3, 100 random samples were drawn from each of the news sources for manual validation before applying the predicted crime locations for use. The results from the validation are classified into two:

i. Correctly deduced location: all deduced location matched the real incident location.

ii. Unknown location: a small fraction of the sample returned “unknown”, which is a result of the rule-based validation scripted for NER when no entity is matched from the Nigerian state reference created.

When further analysis was done on the news texts that had “unknown” as location, it was observed that these articles do not unambiguously specify a Nigerian state as the incident location, thereby making it impossible to match with the 37 states reference. For instance, DailyTrust news produced a total of 121 records of “unknown” location out of the 1193 records of crime news scraped- that is approximately 10 % of the total news. Figure 8 and Figure 9 show two samples from the list of rows with undetected location.

```
#Screening the news with unknown Location
dataframe['News'][6]
```

```
'The police on Wednesday arraigned a 29-year-old man, Damola Bankole, before an Iyaganku Magistrates’ Court in Ibadan for allegedly stealing a motorcycle worth N650,000.Bankole, whose address was not provided, is standing trial on charges bordering on conspiracy and stealing.He, however, pleaded not guilty to the charges.The prosecutor, David Adepoju, told the court that the defendant committed the offence on December 29, 2025, at about 7:10 am in the Ido area of Ibadan.He alleged that the defendant conspired with others, now at large, to steal a motorcycle worth N650,000 belonging to one Mr. Oyewumi Kolawole. (NAN)Nigerians can now invest ₦2.5 million on premium domains and profit about ₦17-₦25 million. All earnings paid in US Dollars. Rather than wonder, click here to find out how it works.Join Daily Trust WhatsApp Community For Quick Access To News and Happenings Around You.'
```

Figure 8: Screenshot showing a news row with state capital as incident location

While Figure 8 clearly revealed that the incident happened in “Ibadan”, which the NER would have picked up, but since “Ibadan” is not a state in Nigeria and not included in the reference list, it was discarded even though it is the capital of Oyo State. Similarly, Figure 9 shows news row 28 that reads, “The wife of a forest guard killed during a bandits’ attack in Oba-Isin has been released following the payment of a N5 million ransom, a senior community official confirmed on Tuesday. The Otun to the Kabiyesi…”

```
[6]: #Screening the news with unknown Location
     dataframe['News'][28]
```

```
[6]: 'The wife of a forest guard killed during a bandits’ attack in Oba-Isin has been released following the payment of a N5 million ransom, a senior community official confirmed on Tuesday.The Otun to the Kabiyesi (the traditional ruler’s second-in-command), Shola Oba Ogunleye, confirmed the killing of Mr. Raheem Ogunrinde, popularly known as Baba Kafaya, and the subsequent release of his wife, Mrs. Funke Ogunrinde, on Tuesday.“His abducted wife has been released after the payment of N5m. We had to take a loan, sell property, and borrow money to pay the ransom to save her, as the children her late husband left behind are still very young.“We also call on those who fled the community to return, as things are now stable and, by the grace of God, there should be no further incidents,” he said while speaking with Daily Trust.The tragedy unfolded over the weekend when bandits stormed Oba-Isin around 7 p.m., throwing the community into a panic. During the attack, Mr. Ogunrinde engaged the assailants in a gun duel but was fatally shot. Following the attack, many residents fled to neighboring towns for safety.Initially, the abductors had demanded a staggering N100 million ransom for the release of Mrs. Ogunrinde, according to a family source who spoke to journalists.“We were called by the bandits and told to pay N100 million if we wanted our mother alive. We were moving around to raise the funds and even requested that the amount be reduced, but they did not initially agree,” the source said.Security operatives have since taken over Oba-Isin, keeping a close watch on the town to prevent further attacks.Nigerians can now invest ₦2.5 million on premium domains and profit about ₦17-₦25 million. All earnings paid in US Dollars. Rather than wonder, click here to find out how it works.Join Daily Trust WhatsApp Community For Quick Access To News and Happenings Around You.'
```

Figure 9: Screenshot showing another news row with unambiguous incident location

Oba-Isin is a locality in South-western Nigeria but within a state which was not mentioned throughout the article. At the end of the validation, the 121 rows were discarded from this source. Both results also confirmed the inverted pyramid model of reporting by mentioning the incident location in the first paragraph.

### 3.1.4. National and State-Level Crime Distribution

Following the harmonisation of the three news sources as described in Section 2.5, a total of 3,672 crime articles were recorded across all states as shown in Table 2. However, after manual cross-validation, 25 articles were identified from AIT News as misleading and therefore discarded, leaving a final overall total of 3647 news articles across sources. The total crime records by category are: Violence (1,493 incidents, 40.9% of the corpus), Fraud (1,088; 29.8%), Kidnapping (617; 16.9%), and Murder (449; 12.3%).

The national total when filtered by source is: Channels TV (1,876 incidents; 51.4% of the corpus), Daily Trust (1,072; 29.4%), and AIT News (699; 19.2%). Channels Television's contribution was more than double that of AIT News, which shows a big difference in the scale of crime coverage between the two outlets over the study period, irrespective of the crime type or state.

Dominant crime category by state: Violence-tagged crimes dominated in 21 of the 37 states, Fraud in 10 states, Kidnapping in 5 states and Murder in only one state.

Top ten states with high crime records: Lagos (441 total incidents), Abuja (298), Kaduna (206), Edo (173), Niger (172), Ogun (161), Kano (151), Kwara (150), Katsina (150) and Ondo (133). Figure 10 visualises the top states, while Table 3 shows the distribution of the records across sources.

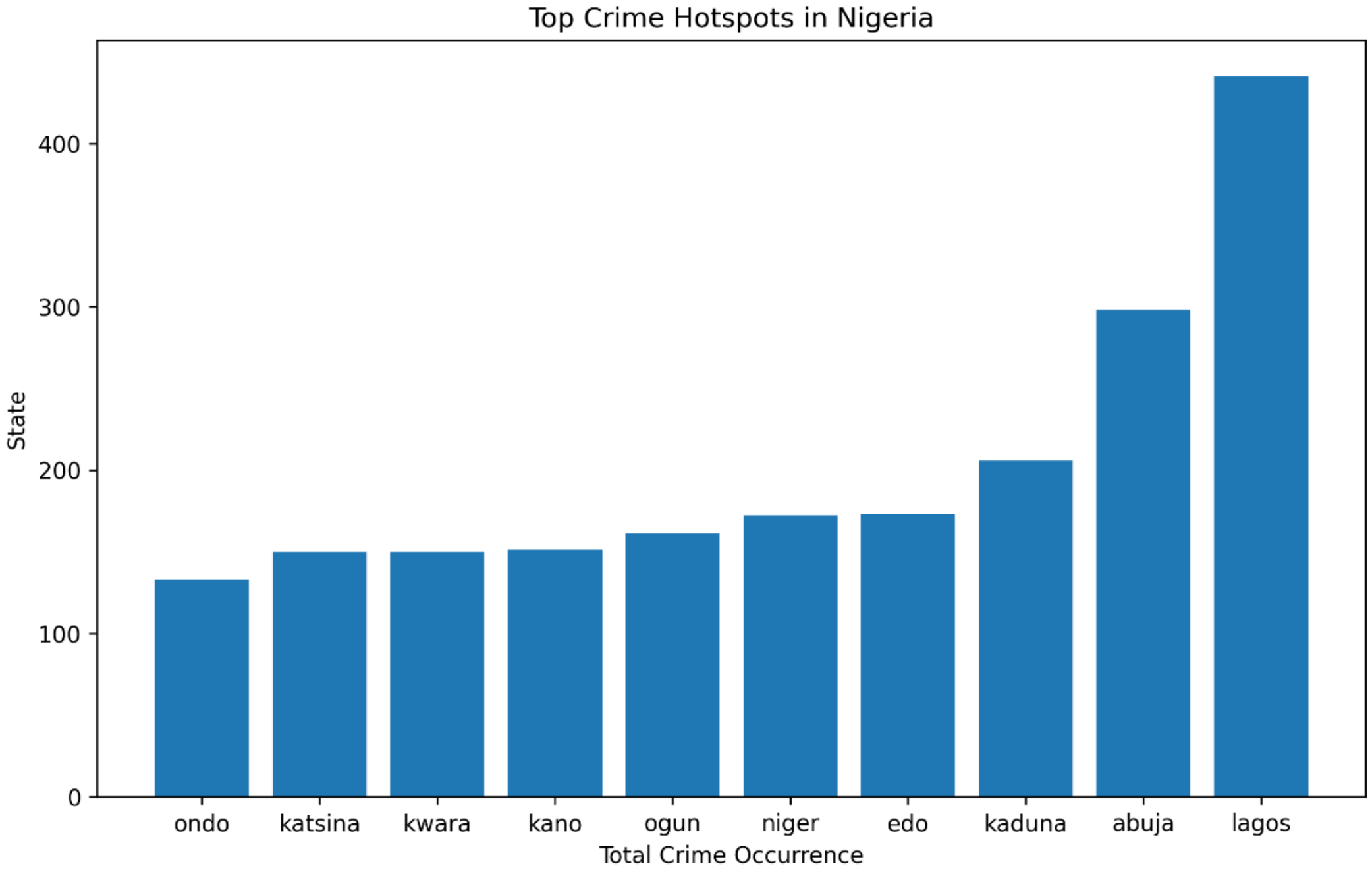

Figure 10: Top 10 states with high crime records

Table 3: Top 10 states with high crime records and their distributions across sources

| Ranking | States | Total | AIT | Channels | Daily Trust |
| --- | --- | --- | --- | --- | --- |
| 1 | Lagos | 441 | 51 | 268 | 122 |
| 2 | Abuja | 298 | 43 | 185 | 70 |
| 3 | Kaduna | 206 | 22 | 115 | 69 |
| 4 | Edo | 173 | 22 | 54 | 97 |
| 5 | Niger | 172 | 60 | 70 | 42 |
| 6 | Ogun | 161 | 6 | 100 | 55 |
| 7 | Kano | 151 | 18 | 35 | 98 |
| 8 | Kwara | 150 | 19 | 61 | 70 |
| 9 | Katsina | 150 | 54 | 91 | 5 |
| 10 | Ondo | 133 | 31 | 73 | 29 |

Lowest-volume states were Bayelsa, Gombe, and Jigawa (18 incidents each), Yobe (26), and Adamawa (28).

### 3.1.5. Cross-Media Reporting Consistency

As defined in Section 2.5, the coefficient of variation (CV) was computed per state and crime category across the three media outlets. Niger State had an overall volume of 172, with low disparity across every crime category examined. In the Kidnapping category, the highest variability was recorded for Abia State with a CV of 1.52, followed by Taraba (CV=1.38). In the fraud category, Ekiti has the highest disparity, with a CV of 1.55. For murder, Borno (CV = 1.42) had the highest CV value, while Akwa Ibom (1.18) had the highest CV value in the violence category. Notably, Oyo State had the lowest CV value in the violence crime category, with a total of 31 recorded violence incidents across the three outlets.

Two states showed disparity patterns across multiple crime categories. Borno exhibited high CV in three of the four categories (Fraud, Murder, and Violence) despite a comparatively modest total volume (74 incidents). Delta, on the other hand, showed low CV in three of the four categories (Kidnapping, Murder, and Violence), with only Fraud reporting at a more moderate level of cross-outlet agreement (CV = 0.74)

## 3.2. Discussion

The violence category dominating as the leading category in 21 out of 37 states should be interpreted with reference to how the category was constructed: The Violence category in this study combined original Abuse and Domestic Violence labels during annotation, which gave it a broader scope than the other three categories, thereby accommodating more similarly described crime during classification. Its national dominance may therefore partly reflect category broadness rather than crime pattern.

Despite the breadth and dominance of the “violence” category, Kaduna and Katsina states still stood out as kidnapping-dominating states. This is consistent with their established profile in kidnapping-related activities (Gana & Yusufu 2023; Aderinto et al., 2026). Lagos, Abuja and Kaduna rank as the three most frequently reported crime location is in tandem with the 2016 national crime report by the National Bureau of Statistics (NBS), citing Lagos and Abuja as the locations with the highest numbers of reported crimes in Nigeria (Adeyemi et al., 2021), with Yusuf & Oladayo (2025) affirming Abuja-Kaduna as one of the nation’s most dangerous kidnapping corridors.

The most consistent multi-category disparity signal identified in this study is Borno State’s elevated coefficient of variation across Fraud, Murder, and Violence reporting. It shows cross-outlet disagreement in harmonising other crime categories to match its real-world news profile. Borno have been reported severally as a station for ISWAP and Boko Haram conflicts in Nigeria (Olejeme et al., 2025).

Delta State's comparatively low disparity across most categories, at a moderate overall volume, does not correspond to any existing claim in the literature and is presented as a pattern for future investigation.

## 4. Conclusion

This study developed and applied a text-mining pipeline to extract, classify, and detect locations for crime-related reports from three Nigerian online news outlets, and to quantify how consistently these outlets report the same underlying crime picture. Out of the 3,994 articles retrieved between 2022 and 2026, 3,647 were ultimately classified and assigned to a valid state, with 25 extra articles selectively discarded from AIT News reports after manual inspection. Reported crime was concentrated in Lagos, Abuja, and Kaduna, with Violence being the most dominant category nationally, and Kaduna and Katsina notably distinguished by kidnapping dominance consistent with their established security profile.

The study's cross-media disparity analysis constitutes its principal methodological contribution: reporting consistency was found to vary as an independent, state-level characteristic rather than as a function of coverage volume, with Borno State showing broad disparity plausibly linked to conflict-zone access constraints, and Delta State showing comparatively consistent cross-outlet agreement. These findings support the pipeline's value as a transparent, locally validated alternative to opaque automated event-coding tools, while underscoring that its outputs describe reported crime and media consistency rather than crime incidence, risk, or trend. Future work incorporating population normalisation, temporal analysis, and cross-outlet event de-duplication would further strengthen the causal and comparative claims this framework can support.